# Analysis of the Point Spread Function of Superlenses Excited at Complex Frequencies

Vitali Kozlov[1], Jacob Khurgin[2] and Andrea Alù[1,3]

[1]*Photonics Initiative, Advanced Science Research Center, City University of New York, New York, New York 10031, USA*

[2]*Department of Electrical and Computer Engineering, Johns Hopkins University, Baltimore, Maryland 21218, USA*

[3]*Physics Program, Graduate Center, City University of New York, New York, NY 10016, USA*

**Abstract –** We develop an analytical framework and closed-form expressions describing the space-time point spread function (PSF) of fields and resulting resolution of superlenses excited by complex-frequency excitations. By evaluating the optical transfer integral in the complex-frequency domain, we identify an asymptotically second-order pole at the surface plasmon polariton resonance permitting joint space-time residue analysis. We demonstrate that the spatial bandwidth of such lenses, when excited at complex frequencies, grows logarithmically over time, resulting in progressively improving resolution. The gradual increase is attributed to the time it takes for the evanescent waves to effectively couple the two polariton modes of the lens, resonating along the two planar surfaces, where higher momentum components of the field require longer time to build up owing to the stronger attenuation within the material. An asymptotic expression for the field PSF is shown to be in good agreement with numerical simulations, persisting beyond the ideal "causal-perfect" regime, where both permittivity and permeability match the lens to free space at a single complex frequency, extending the result to the more practical nonmagnetic thin superlens, often referred to as the “poor-man’s” lens. For such lenses, the resolution improvement holds up to a cutoff wavenumber set by the electrical thickness of the lens, which recedes to infinity for increasingly thin lenses, whereas for the causal-perfect lens it continues without bound. Furthermore, we show that despite the numerous material and geometric parameters necessary to adequately model such lenses, it is nevertheless possible to quantify performance by combining those parameters into a single lens quality factor. The resulting dimensionless coordinates encompass all planar superlenses, allowing fair comparison and standardization using only a few key performance metrics.

## 1. Introduction

While the origin of double-negative metamaterials can be traced to earlier times [1], it was the discovery of the superlens made from double-negative materials that attracted great interest to the field of metamaterials, owing to its promise to overcome the diffraction limit of ordinary lenses [2–11]. While early theoretical approaches dubbed this device a ‘perfect’ lens, realistic materials remained hindered by loss and dispersion, in practice limiting the achievable resolution [12–15]. It was recently suggested and demonstrated that these detrimental effects can be somewhat mitigated by temporally shaping the excitation signal into what became termed as complex-frequency waves (CFW), which are specifically tailored to access desirable material properties in the complex-frequency domain [16–21]. These excitations promise fascinating pathways towards tackling the problem of material loss, sometimes described as possessing ‘loss compensation’ mechanisms owing to inherent ‘virtual gain’, whereby a decaying excitation with the right frequency and attenuation profile can access desirable material responses in the complex frequency domain, rather than using real (harmonic) frequency excitations.

Despite growing interest [22], the main approach to modeling complex frequency excitation of superlenses in the literature remains either heuristic, or otherwise fully numerical, achieved by employing computationally heavy full-wave time-domain simulations. Few theoretical investigations have addressed this topic [21,22], yet to date no closed form expression for the point spread function (PSF) was concretely derived. While contemporary numeric solvers are robust and effective, they must sweep over a very large parameter space in order to capture the physics behind the results, which can often be too large to adequately explore with the same confidence provided by closed form analytic solutions. Furthermore, such brute force investigations become particularly difficult to compute at large times, when the exponentially decaying excitation energy is converging towards the numerical noise floor. In our companion paper [23], we analyze how the resolution of realistic lossy superlenses may be improved with complex-frequency waves in the presence of realistic noise. Since resolution continues to increase progressively with time, high SNR scenarios necessitate increasing temporal computation far into the decaying tail of the response, where numeric errors become dominant.

We address this challenge by presenting a rigorous analytical study of the problem of imaging a dipole oscillating at complex-valued frequency through a dielectric slab of dispersive Lorentzian material. The paper is organized as follows: we first formalize the complex-frequency wave excitation using the double-sided Laplace transform, subsequently defining the complex-frequency domain field PSF and optical transfer function (OTF). We then detail the topology of the OTF in the complex-frequency plane, identifying asymptotic second-order poles at the polariton resonance frequency, where the material permittivity achieves negative unity. We formally distinguish between two regimes: the "causal-perfect" superlens, where permittivity and permeability simultaneously reach negative unity at the polariton resonance, and the "poor-man” superlens, which relies solely on free-space permeability. We analytically prove that in both configurations, the excitation of degenerate polaritons whose loss is mitigated by the complex-frequency excitation yields a logarithmically growing spatial bandwidth, producing a resolution that progressively enhances over time. This growth is unbounded for the causal-perfect lens, while for the poor-man’s lens it saturates at a cutoff wavenumber set by the electrical thickness of the lens, which recedes to infinity for increasingly thin lenses. Finally, we derive an asymptotic, closed-form space-time solution for the PSF of the causal-perfect lens and demonstrate its continued validity for electrically thin poor-man superlenses. The resulting solutions allow for deep physical insight into the operation of such lenses under complex-frequency excitation, as discussed and summarized in the conclusion section.

## 2. Complex-frequency excitations of $n^{th}$ order

Throughout this manuscript the phasor convention for a plane wave travelling in the direction $z$ is denoted as $e^{-i\omega t+ikz}$, conforming to the Fourier transform definition

$$\mathcal{F}\{g(t)\}(\omega) \equiv \tilde{g}(\omega) = \int_{-\infty}^{\infty} g(t)e^{i\omega t}\, dt. \tag{1}$$

Since we explore complex-frequency excitations, the natural extension of this expansion is the double-sided Laplace transform [24]:

$$\mathcal{L}\{g(t)\}(s) \equiv \hat{g}(s) = \int_{-\infty}^{\infty} g(t)e^{-st}\, dt, \tag{2}$$

where the over-hat indicates the transformed function. The analytical continuation $\omega \to \tilde{\omega} = \omega_r + i\omega_i$ allows identifying the relationship between the two common complex frequency notations:

$$s = \omega_i - i\omega_r. \tag{3}$$

The complex-frequency dipole excitation of order $n$ with normalized integrated moment $\int_{-\infty}^{\infty} |p_n(t)|^2 dt = P^2$ is defined as

$$p_n(t) = P_n t^{n-1} e^{-\alpha t} \, sin(\omega_0 t) \, u(t), \tag{4}$$

where $\alpha > 0$ and $u(t)$ is the Heaviside step function. The Laplace transform of these dipolar excitations is given by

$$\hat{p}_n(s) = \mathcal{L}\{p_n(t)\} = \frac{P_n(n-1)!}{2i} \frac{1}{(s-s_e)^n} + c.c, \tag{5}$$

where “c.c” stands for the complex conjugate, while the $n$-degenerate excitation poles are denoted as $s_e = -\alpha + i\omega_0$ and the normalization factor is approximated by assuming high excitation frequencies $\omega_0$

$$P_n \approx \frac{2^n |\alpha|^{n-\frac{1}{2}}}{\sqrt{(2n-2)!}} P. \tag{6}$$

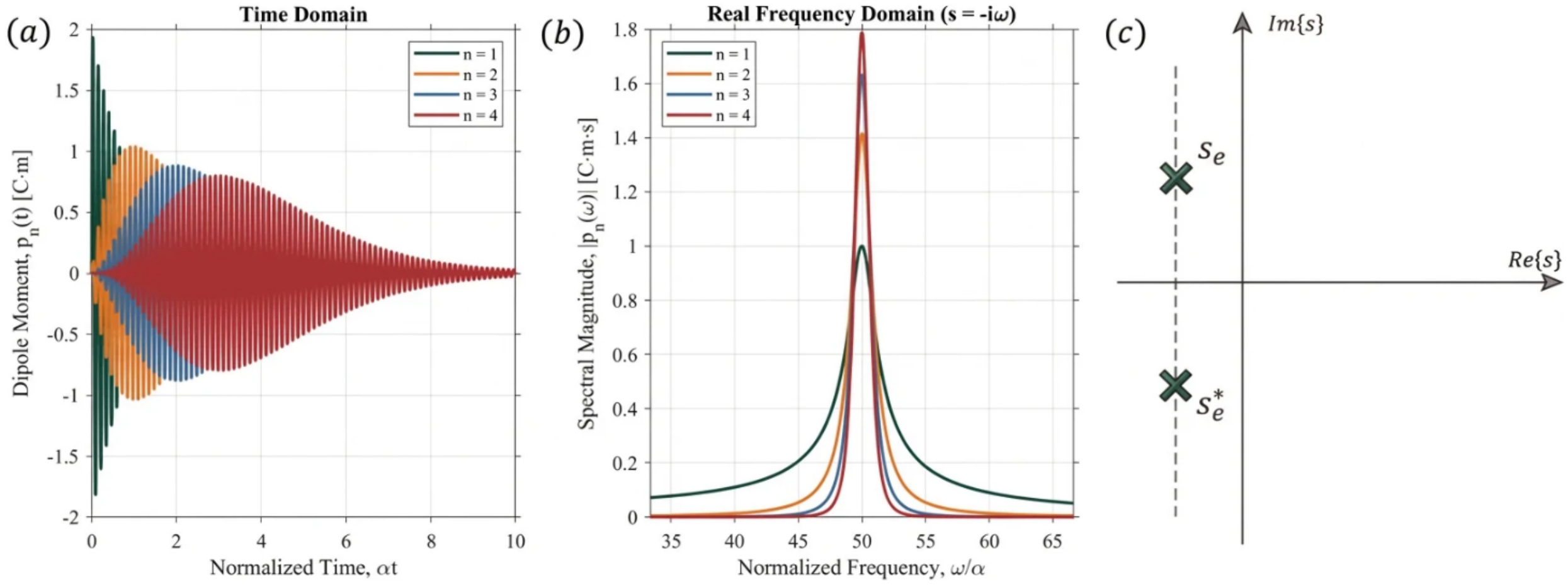

*Figure 1: Energy normalized complex-frequency wave excitations of $n^{th}$ order with real frequency $\omega_0 = 50\ [rad/s]$ and decay rate $\alpha = 1[rad/s]$ plotted in the (a) time domain, (b) real frequency domain and (c) complex-frequency domain.*

A useful related excitation scheme that will be employed in the following is the temporally truncated excitation, defined as

$$p_n(t, T) = p_n(t)u(T - t). \tag{7}$$

The double-sided Laplace transform of this expression is found by noting that temporal multiplication is the same as *s*-space differentiation, resulting in

$$\hat{p}_n(s, T) = P_n \frac{(n-1)!}{2i} \frac{\left[1 - e^{-(s-s_e)T} \sum_{j=0}^{n-1} \frac{T^j}{j!} (s - s_e)^j\right]}{(s - s_e)^n} + c.c. \tag{8}$$

It is straightforward to show that the limit of Eq. (8) at infinite $T$ recovers Eq. (5).

## 3. Dipole imaging through dispersive planar slabs

We consider the problem of an arbitrarily polarized radiating dipole $\hat{\boldsymbol{p}}(s)$ above a dispersive substrate as shown in Fig. 2.

### 3.1 Complex-frequency domain optical transfer function

The complex-frequency domain electric field in the imaging plane $\boldsymbol{r} = \begin{pmatrix} x \\ y \\ -2d + z_0 \end{pmatrix}$ can be derived by plane wave decomposition [25]:

$$\begin{aligned} \hat{\boldsymbol{E}}(x, y, s) &= -\frac{i\mu_0 s^2}{8\pi^2} \iint\limits_{-\infty}^{\infty} \left[\overleftrightarrow{\boldsymbol{M}}_s(k_x, k_y, s) + \overleftrightarrow{\boldsymbol{M}}_p(k_x, k_y, s)\right] \hat{\boldsymbol{p}}(s)\, e^{i[k_x x + k_y y + k_z d]} dk_x dk_y \\ &\equiv \frac{1}{4\pi^2} \iint\limits_{-\infty}^{\infty} \overleftrightarrow{\boldsymbol{\Theta}}(k_x, k_y, s) \hat{\boldsymbol{p}}(s) e^{i[k_x x + k_y y + k_z d]} dk_x dk_y, \end{aligned} \tag{9}$$

where $\overleftrightarrow{\mathbf{\Theta}}(k_x, k_y, s)$ is the optical transfer function (OTF), $k_z(k_x, k_y, s) = i\sqrt{\left(\frac{s}{c}\right)^2 + k_x^2 + k_y^2}$, and

$$
\begin{aligned}
\overleftrightarrow{\boldsymbol{M}}_s(k_x, k_y, s) &= \frac{T_s(k_x, k_y, s)}{k_z(k_x^2 + k_y^2)} \begin{pmatrix} k_y^2 & -k_x k_y & 0 \\ -k_x k_y & k_x^2 & 0 \\ 0 & 0 & 0 \end{pmatrix}, \\
\overleftrightarrow{\boldsymbol{M}}_p(k_x, k_y, s) &= -\frac{T_p(k_x, k_y, s)}{(k_x^2 + k_y^2)} \left(\frac{c}{s}\right)^2 \begin{pmatrix} k_x^2 k_z & k_x k_y k_z & k_x(k_x^2 + k_y^2) \\ k_x k_y k_z & k_y^2 k_z & k_y(k_x^2 + k_y^2) \\ k_x(k_x^2 + k_y^2) & k_y(k_x^2 + k_y^2) & \dfrac{(k_x^2 + k_y^2)^2}{k_z} \end{pmatrix},
\end{aligned} \tag{10}
$$

while the *s*-polarized (TE) and *p*-polarized (TM) Fabry-Perot transfer functions are given by

$$
\begin{aligned}
T_s(k_x, k_y, s) &= \frac{4 k_z q_z \hat{\mu}(s) e^{i q_z d}}{(q_z + \hat{\mu}(s) k_z)^2 - (q_z - \hat{\mu}(s) k_z)^2 e^{2 i q_z d}} \equiv \frac{N_s(k_x, k_y, s)}{D_s(k_x, k_y, s)}, \\
T_p(k_x, k_y, s) &= \frac{4 k_z q_z \hat{\varepsilon}(s) e^{i q_z d}}{(q_z + \hat{\varepsilon}(s) k_z)^2 - (q_z - \hat{\varepsilon}(s) k_z)^2 e^{2 i q_z d}} \equiv \frac{N_p(k_x, k_y, s)}{D_p(k_x, k_y, s)},
\end{aligned} \tag{11}
$$

where $q_z(k_x, k_y, s) = i\sqrt{\varepsilon(s)\mu(s)\left(\frac{s}{c}\right)^2 + k_x^2 + k_y^2}$ and $N_{s,p}(k_x, k_y, s), D_{s,p}(k_x, k_y, s)$ are the numerator and denominators that will be important in the following for calculating the pole residues. Since Eq. (9) is a rather cumbersome matrix expression with a two dimensional integral, it is convenient to work with a simplified version instead, as discussed below.

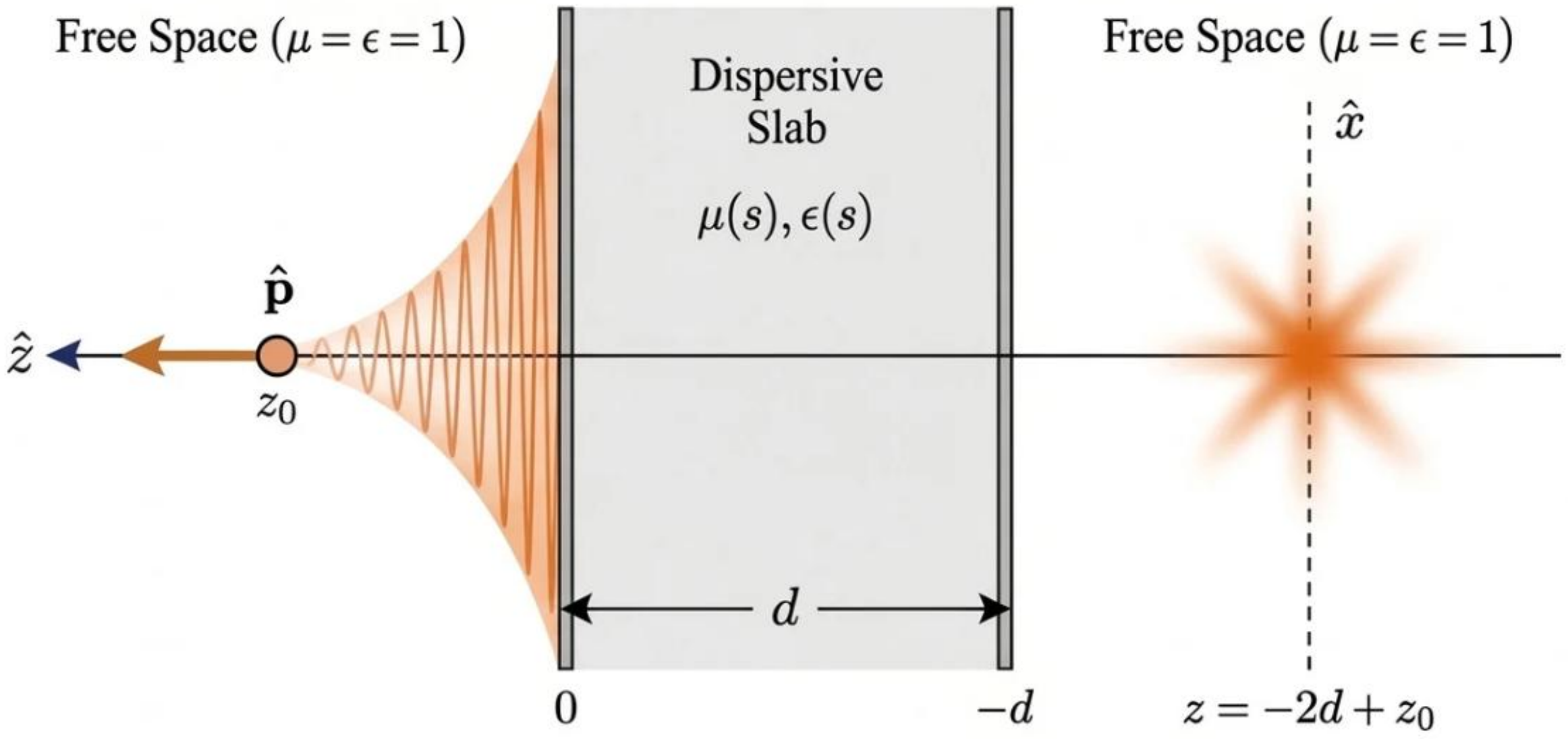

*Figure 2: The imaging setup – an electric dipole p emits a complex frequency wave above a planar slab. The image forms on the x-y plane.*

### 3.1.1 *P*-polarized dipole: simplified OTF ($\Theta_{zz}$) and the field point spread function

The equations in the previous section can be greatly simplified if we assume a *p*-polarized dipole, i.e. $\boldsymbol{p}(s) = p(s)\hat{\boldsymbol{z}}$. If we are only interested in the *z* component of the field, Eq. (9) reduces to

$$\begin{aligned}
\hat{E}_z(x,y,s) = \hat{\boldsymbol{z}} \cdot \hat{\boldsymbol{E}}(x,y,s) &= -\frac{i\mu_0 s^2 \hat{p}(s)}{8\pi^2} \iint_{-\infty}^{\infty} \hat{\boldsymbol{z}} \cdot \overleftrightarrow{\boldsymbol{M}}_p(k_x,k_y,s) \cdot \hat{\boldsymbol{z}}\, e^{i[k_x x + k_y y + k_z d]} dk_x dk_y \\
&= \frac{i\mu_0 s^2 \hat{p}(s)}{8\pi^2} \iint_{-\infty}^{\infty} \frac{T_p(k_x,k_y,s)(k_x^2 + k_y^2)}{k_z} \left(\frac{c}{s}\right)^2 e^{i[k_x x + k_y y + k_z d]} dk_x dk_y,
\end{aligned} \tag{12}$$

where we note that the factor $\frac{(k_x^2+k_y^2)}{k_z}\left(\frac{c}{s}\right)^2$ is the *k*-space amplitude of the point dipole plane wave decomposition and for a perfect lens ($\hat{\varepsilon}(s) = \hat{\mu}(s) = -1$) we have the slab transfer function $T_p(k_x,k_y,s) = e^{-ik_z d}$, which perfectly cancels the propagation exponent in the integral, producing a perfect point source image. Eq. (12) can be further simplified by defining $k_x^2 + k_y^2 = k_\rho^2$ , $k_z(k_\rho,s) = i\sqrt{\left(\frac{s}{c}\right)^2 + k_\rho^2}$, $q_z(k_\rho,s) = i\sqrt{\hat{\varepsilon}(s)\hat{\mu}(s)\left(\frac{s}{c}\right)^2 + k_\rho^2}$ and transforming the integral to cylindrical coordinates

$$\hat{E}_z(x,y,s) = \frac{i\mu_0 c^2 \hat{p}(s)}{8\pi^2} \int_0^\infty \frac{k_\rho^3}{k_z(k_\rho,s)} T_p(k_\rho,s) e^{ik_z(k_\rho,s)d} \left[\int_0^{2\pi} e^{ik_\rho[x\cos(\theta)+y\sin(\theta)]} d\theta\right] dk_\rho, \tag{13}$$

where the angular integral $\int_0^{2\pi} e^{ik_\rho[x\cos(\theta)+y\sin(\theta)]} d\theta = 2\pi J_0\left(k_\rho\sqrt{x^2+y^2}\right) \equiv 2\pi J_0(k_\rho \rho)$ is known to be related to the Bessel function. If we look only on the radial line denoted by the coordinate $\rho$ in the image plane (as in Fig. 2), we find

$$\frac{i\hat{p}(s)}{4\pi\varepsilon_0} \int_0^\infty \frac{T_p(k_\rho,s)}{k_z(k_\rho,s)} e^{ik_z(k_\rho,s)d} J_0(k_\rho \rho) k_\rho^3\, dk_\rho \equiv \frac{\hat{p}(s)}{2\pi} \int_0^\infty \hat{\tilde{\tilde{\Theta}}}_{zz}(k_\rho,s) J_0(k_\rho \rho) k_\rho dk_\rho \equiv \hat{E}_{PSF}(\rho,s), \tag{14}$$

where we identify the field point spread function (FPSF), while $\hat{\tilde{\tilde{\Theta}}}_{zz}(k_\rho,s)$ is the simplified OTF for this dipole orientation.

### 3.1.2 Complex-frequency domain maps of $\varepsilon$(s) and $\mu$(s): poles, zeros and the polariton resonance

The material composing the lens is assumed to be of Lorentzian type, ensuring causality:

$$\begin{aligned}
\hat{\varepsilon}(s) &= 1 + \frac{\omega_{pe}^2}{s^2 + s\gamma_e + \omega_{0e}^2}, \\
\hat{\mu}(s) &= 1 + \frac{\omega_{pm}^2}{s^2 + s\gamma_m + \omega_{0m}^2},
\end{aligned} \tag{15}$$

where the poles are given by $s_p^{e,m} = -\frac{\gamma_{e,m}}{2} \pm i\sqrt{\omega_{0e,m}^2 - \left(\frac{\gamma_{e,m}}{2}\right)^2}$ , while the zeros are $s_0^{e,m} = -\frac{\gamma_{e,m}}{2} \pm i\sqrt{\omega_{0e,m}^2 + \omega_{pe,m}^2 - \left(\frac{\gamma_{e,m}}{2}\right)^2}$, allowing to rewrite Eq (15) as a ratio

$$\begin{aligned}
\hat{\varepsilon}(s) &= \frac{(s - s_0^e)(s - s_0^{e*})}{(s - s_p^e)(s - s_p^{e*})}, \\
\hat{\mu}(s) &= \frac{(s - s_0^m)(s - s_0^{m*})}{(s - s_p^m)(s - s_p^{m*})},
\end{aligned} \tag{16}$$

where the asterisk indicates complex conjugation. Of special interest for the purpose of perfect imaging is the location of the point where $\varepsilon(s) = \mu(s) = -1$, which coincides with the surface plasmon polariton (SPP) complex frequency resonance $s_{SPP}^{e,m} = -\frac{\gamma_{e,m}}{2} \pm i\sqrt{\omega_{0e,m}^2 + \frac{\omega_{pe,m}^2}{2} - \left(\frac{\gamma_{e,m}}{2}\right)^2}$. The complex-frequency domain pole-zero map of the Lorentzian materials is shown in Fig. 3.

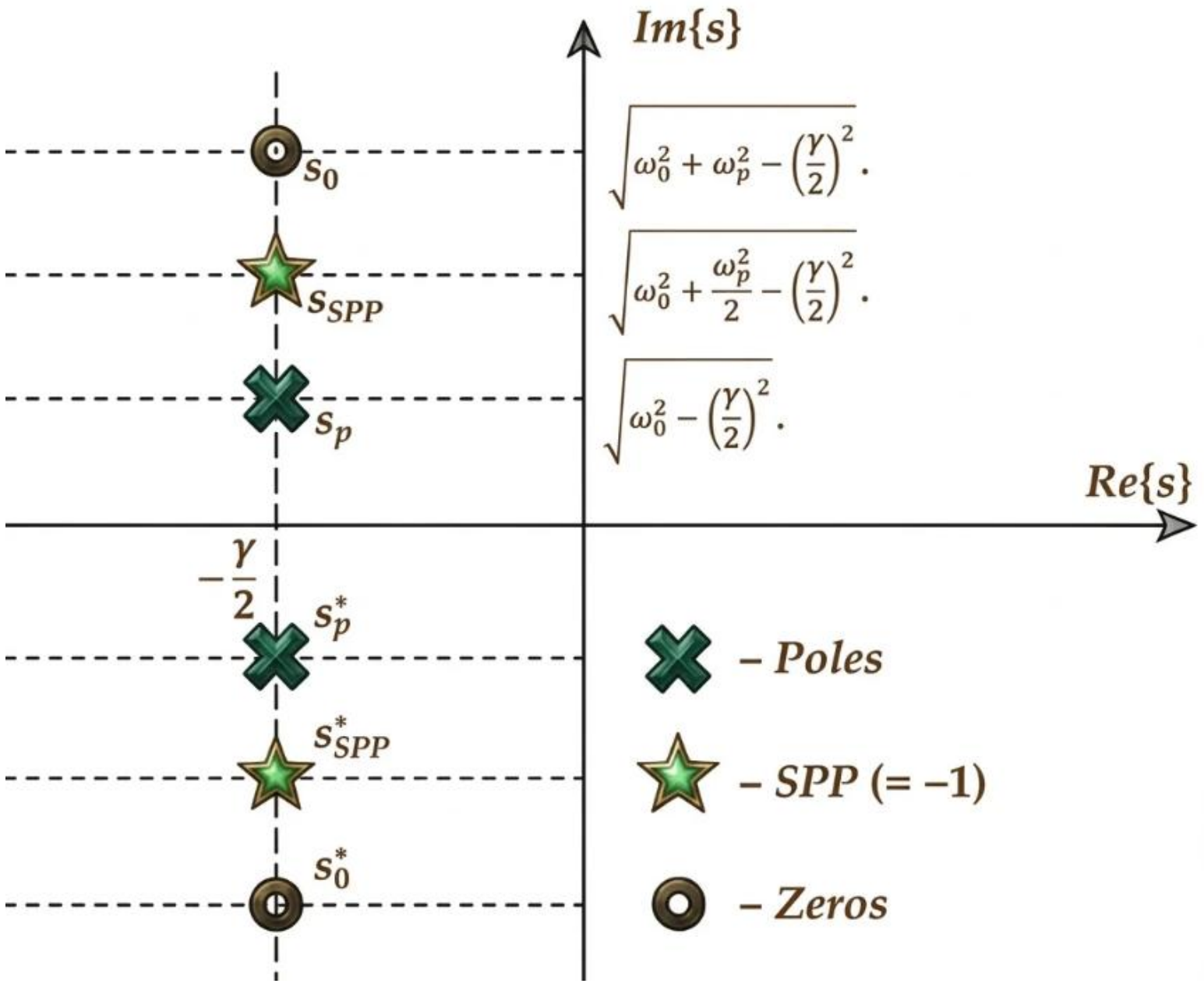

*Figure 3: Complex-frequency pole-zero map of the Lorentzian material functions $\varepsilon(s), \mu(s)$, assuming lossy medium. For gain material ($\gamma_{e,m} < 0$) the image is flipped around the imaginary line.*

The SPP resonance is the target of our complex-frequency excitation, as discussed below. The OTF is far more complex, with infinite poles, zeros and a branch cut. However, due to the full Lorentzian model of the material, it is well behaved for the purposes of complex integration using the residue theorem. We also note that, at least in principle, obtaining both $\varepsilon(s_{SPP}) = \mu(s_{SPP}) = -1$ at the same complex frequency is compliant with causality. This type of lens will be referred to as *'causal-perfect'* while a lens with $\varepsilon(s_{SPP}) = -1, \mu(s_{SPP}) = 1$ is the *'poor-man'* lens.

### 3.1.3 Complex-frequency domain map of $\hat{\tilde{\tilde{\Theta}}}_{zz}(k_\rho, s)$: poles, zeros and branch cuts

The complex-frequency poles $s_p(k_\rho)$ of the simplified OTF are those of the transmission coefficient $T_p(k_\rho, s)$ in Eq. (11), which can be found by searching for the zeros of the denominator $D_p(k_\rho, s) = \left(e^{2iq_z(k_\rho,s)d} - 1\right)D_+(k_\rho, s)D_-(k_\rho, s) = 0$, and can be separated into the symmetric and anti-symmetric branches respectively:

$$
\begin{aligned}
D_+(k_\rho, s) &\equiv iq_z(k_\rho, s) \tan\left(\frac{q_z(k_\rho, s)d}{2}\right) - \hat{\varepsilon}(s)k_z(k_\rho, s) = 0, \\
D_-(k_\rho, s) &\equiv iq_z(k_\rho, s) \cot\left(\frac{q_z(k_\rho, s)d}{2}\right) + \hat{\varepsilon}(s)k_z(k_\rho, s) = 0,
\end{aligned}
\tag{17}
$$

where we note that the zeros of $k_z(k_\rho, s)$, which is at the denominator of the OTF, do not produce a pole due to cancelation with the zero of the slab transfer function $T_p(k_\rho, s)$. Two poles are of particular interest here, as they are the only ones remaining at the limit of Eq. (17) at high wavenumbers, denoted as $\lim\limits_{k_\rho \to \infty} s_{p\pm}(k_\rho) = s_{SPP}^{e,m}$. These poles are conveniently converging to the SPP point we plan to excite. We are interested in tracking the approaching trajectory of these poles with increasing $k_\rho$. To this end we define $\delta s = s - s_{SPP}$ as the distance from the SPP point in the complex-frequency domain and approximate the permittivity function around that value to first order:

$$
\begin{aligned}
\hat{\varepsilon}(s) &\approx \hat{\varepsilon}(s_{SPP}) + \hat{\varepsilon}'(s_{SPP})\delta s, \\
\hat{\mu}(s) &\approx \hat{\mu}(s_{SPP}) + \hat{\mu}'(s_{SPP})\delta s,
\end{aligned}
\tag{18}
$$

where $\{\hat{\varepsilon}'(s_{SPP}), \hat{\mu}'(s_{SPP})\} = -\frac{4(2s_{SPP}+\gamma_{e,m})}{\omega_{pe,m}^2}$. This result can be substituted into Eq. (17) after approximating for large $k_\rho$ using the asymptotic expressions $\tanh(x) \sim 1 - 2e^{-2x}$, $\coth(x) \sim 1 + 2e^{-2x}$ and the first order Taylor expansion of the square root:

$$
\begin{aligned}
\left(1 + \frac{\hat{\varepsilon}(s)\mu(s)}{2}\left(\frac{s}{ck_\rho}\right)^2\right)(1 \mp 2e^{-k_\rho d}) + \left(1 + \frac{1}{2}\left(\frac{s}{ck_\rho}\right)^2\right)\hat{\varepsilon}(s) \sim (\hat{\varepsilon}(s) + 1) \mp 2e^{-k_\rho d} \\
+ \frac{\hat{\varepsilon}(s)}{2}\left(\frac{s}{ck_\rho}\right)^2 (1 + \mu(s)) = 0.
\end{aligned}
\tag{19}
$$

Substituting $s = s_{p\pm}$ into Eq. (19) and keeping only the linear terms in $\delta s$ (which requires substituting $s = s_{SPP} + \delta s$ and Eq. (18) for the material parameters):

$$
\delta s_\pm(k_\rho) \sim \frac{\pm 2e^{-k_\rho d} + \frac{1}{2}\left(\frac{s_{SPP}}{ck_\rho}\right)^2 (1 + \hat{\mu}(s_{SPP})) - (\hat{\varepsilon}(s_{SPP}) + 1)}{\varepsilon'(s_{SPP})},
\tag{20}
$$

which reveals the dynamics of the poles as they approach the SPP point with growing $k_\rho$. For the poor-man’s superlens $\hat{\varepsilon}(s_{SPP}) = -1$ while $\hat{\mu}(s_{SPP}) = 1$, which means that while the poles first approach along the imaginary line towards the SPP point with $\sim \pm e^{-k_\rho d}$ dependence, the functional approach later switches so that both poles tend together towards the SPP point as $\sim \frac{1}{k_\rho^2}$, almost entirely located on the imaginary line, at what is a relatively slow approach compared to the initial exponential decay. For the causal perfect lens, on the other hand we have both $\hat{\varepsilon}(s_{SPP}) = \mu(s_{SPP}) = -1$, which means the poles tend on the imaginary line with exponential rate all the way to the SPP point.

What happens to all the other poles that exist for finite $k_\rho$ but vanish at the limit? They accumulate at material resonant frequencies $s_p^{e,m}$. This can be understood by noting that the other poles form a “Fabry-Perot ladder”, i.e., an infinite train of equally spaced poles for a given $k_\rho$ (which is related to the incident direction of the plane wave component on the dielectric slab). As $k_\rho$ grows, the spacing between the poles decreases, as seen by considering that the periodic distance is given by $q_z d \sim \sqrt{\hat{\varepsilon}(s)\hat{\mu}(s)\left(\frac{s}{c}\right)^2 + k_\rho^2} \approx m\pi$. To preserve this finite ratio as $k_\rho$ grows, $\hat{\varepsilon}(s)\hat{\mu}(s)$ must grow too and, in the limit $k_\rho \to \infty$, it diverges at its resonant singularity. However, this does not result in an accumulation point of the OTF, as confirmed by writing down the limit of the transfer function in Eq. (11) for large $k_\rho$:

$$
T_p(k_\rho, s) \sim \frac{4\hat{\varepsilon}(s)e^{-k_\rho d}}{(\hat{\varepsilon}(s) + 1)^2}
\tag{21}
$$

which has $\hat{\varepsilon}(s)$ in the numerator as well as its square in the denominator, bringing the OTF to zero at the material resonance, which can be referred to as a ‘phantom accumulation point’. Similar arguments lead to a phantom accumulation point due to the magnetic permeability $\mu(s)$, where this time the dielectric transmission function vanishes due to $T_p(k_\rho, s) \sim \frac{1}{q_z} \to 0$.

Finally, the transfer function also contains a branch cut due to the square roots of $k_z(k_\rho, s)$ alone (since $T_p(k_\rho, s)$ is even in $q_z$). The two branch points of $k_z$ are simply $s_b(k_\rho) = \pm ick_\rho$, which are located on the imaginary line in the complex plane. The results of all the discussion above are summarized schematically in Fig. 4.

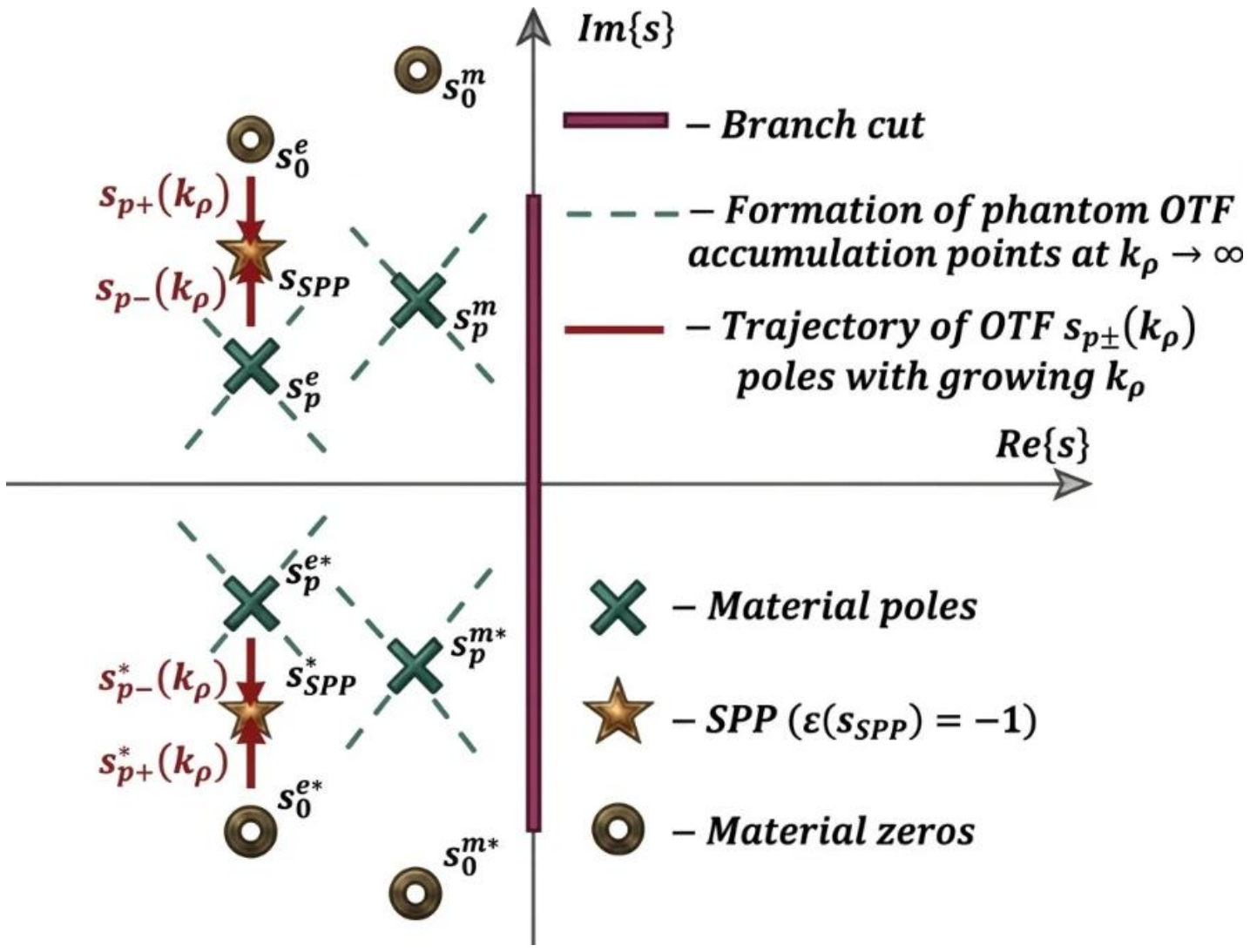

*Figure 4: Schematic complex-frequency map of the OTF, with an asymptotic phantom accumulation point at the material resonant frequencies, and the main poles of interest $s_{p\pm}$ that approach the SPP complex-frequency (where $\hat{\varepsilon}(s_{SPP}) = -1$) with growing $k_\rho$.*

### 3.2 Field PSF of a perfect lens

It is instructive to replace the perfect lens condition $\hat{\varepsilon}(s) = \hat{\mu}(s) = -1 => T_p(k_\rho, s) = e^{-ik_z d}$ into Eq. (14) and solve the integral using Sommerfeld’s identity

$$\int_0^\infty \frac{k_\rho}{\sqrt{a^2 + k_\rho^2}} e^{-|z|\sqrt{a^2+k_\rho^2}} J_0(k_\rho \rho)\, dk_\rho = \frac{e^{-a\sqrt{\rho^2+z^2}}}{\sqrt{\rho^2 + z^2}}, \tag{22}$$

Note that $\frac{k_\rho^3}{\sqrt{a^2+k_\rho^2}} = \frac{k_\rho(k_\rho^2+a^2-a^2)}{\sqrt{a^2+k_\rho^2}} = k_\rho\sqrt{k_\rho^2 + a^2} - a^2 \frac{k_\rho}{\sqrt{a^2+k_\rho^2}}$, allowing us to break down the integral in Eq (14) into two parts, with the first part equaling the second derivative of the Sommerfeld identity with respect to $z$ and the second part being proportional to it. We thus find

$$\hat{E}_z^{perfect\ lens}(\rho, s) = -\hat{p}(s) \frac{e^{-\frac{s}{c}\rho}}{4\pi\varepsilon_0\rho} \left( \left(\frac{s}{c}\right)^2 + \frac{s}{c\rho} + \frac{1}{\rho^2} \right), \tag{23}$$

which is the known dipole field expression [26], which diverges in the image plane when $\rho = 0$ while decaying rapidly with distance $\rho$. This divergence will result in the inability to estimate resolution under realistic signal-to-noise ratio (SNR) conditions, since the diverging point technically possesses infinite energy. A similar diverging issue is also present in other related formulation employing a pinhole instead of a dipole [19].

If we substitute the perfect lens parameters $\varepsilon(s) = \mu(s) = -1, T_p(k_\rho, s) = e^{-ik_z d}$ into Eq. (14), we obtain

$$\hat{E}_z(\rho, s) = \frac{i\hat{p}(s)}{4\pi\varepsilon_0} \int_0^\infty \frac{J_0(k_\rho \rho) k_\rho^3}{k_z(k_\rho, s)} dk_\rho, \tag{24}$$

which is the plane wave decomposition of the source, evaluated at the source plane. The lack of phase delay between the source and image suggests that the image forms instantaneously, faster than information could travel from the source to the image, in breach of causality. This is consistent with the fact that assuming a non-dispersive double-negative material violates the causality constraint and a causal dispersion must be assumed.

### 3.3 Temporal field PSF of causal superlenses

For the causal superlens with Lorentzian material parameters as in Eq. (15), the response is causal. Consider the inverse Laplace transformation of the field (FPSF) in Eq. (14) into the time domain:

$$E_{PSF}(\rho, t) = \Theta_{zz}(\rho, t) * p(t) = \frac{1}{8\pi^2 \varepsilon_0} \int_{-i\infty}^{i\infty} \left[ \int_0^{\infty} \frac{T_p(k_\rho, s)}{k_z(k_\rho, s)} e^{ik_z(k_\rho, s)d} J_0(k_\rho \rho) k_\rho^3 dk_\rho \right] \hat{p}(s) e^{st} ds, \tag{25}$$

where * is the temporal convolution operation. The limit of the OTF at high frequencies is $T_p(k_\rho, s)e^{ik_z(k_\rho, s)d} \sim e^{\frac{-2sd}{c}}$, which is the causal delay of the imaging operation, forcing the closure of the Bromwich integral on the right-hand plane for time $t < \frac{2d}{c}$, where there are no poles or branch cuts, producing a causal response, as expected. Since the integrand of Eq. (25) is not diverging anywhere along the integration path over the spatial wavenumbers, it is enough to look at the tail for very large $k_\rho = k$ to deduce convergence. For every finite complex-frequency s along the path of integration (where s is purely imaginary), the transfer function can be approximated with the asymptotic expressions as in Eq. (21), resulting in

$$E_{PSF}(\rho, t) \approx \left[ \int_{-i\infty}^{i\infty} \frac{\hat{\varepsilon}(s)}{(\hat{\varepsilon}(s) + 1)^2} \hat{p}(s) e^{s\left(t - \frac{2d}{c}\right)} u\left(t - \frac{2d}{c}\right) ds \right] \int_k^{\infty} J_0(k_\rho \rho) k_\rho^2 e^{-2k_\rho d} \, dk_\rho, \tag{26}$$

where $\hat{\varepsilon}(s) \neq -1 \; \forall s \in i\mathbb{R}$ means that the temporal integral can be performed separately, converging for all values t due to the well-behaved nature of the excitation in Eq. (5), and the k-space integral converges due to the exponential decay for all values of $\rho$. We note that at this large $k_\rho$ limit the temporal integral contains a second order pole at the SPP ($\hat{\varepsilon}(s_{SPP}) = -1$) point, as discussed in section 3.1. This suggests that exciting this mode with a complex frequency excitation of order *n* results in a temporal quasi-steady state decaying as $t^{n+1} e^{-\frac{\gamma_e}{2} t}$.

## 4. Time dependent spatial bandwidth of superlenses

Since the OTF is absolutely convergent, we may decompose the solution of the integral in Eq (25) into a signal and interference contribution:

$$E_{PSF}(x, y, t) = S(x, y, t) + I(x, y, t). \tag{27}$$

The signal of interest for the purpose of imaging is the one produced by the symmetric and anti-symmetric modes approaching the SPP excitation point where most of the energy is concentrated, and where super-resolution is expected. Using Eq. (25) and changing the integration order we find

$$S(\rho, t) = \frac{i}{4\pi\varepsilon_0} \int_0^{\infty} Res\left\{ \frac{T_p(k_\rho, s)}{k_z(k_\rho, s)} e^{ik_z(k_\rho, s)d} \hat{p}(s) e^{s\left(t - \frac{2d}{c}\right)} u\left(t - \frac{2d}{c}\right), \{s_{p\pm}(k_\rho), s_{p\pm}^*(k_\rho), s_e, s_e^*\} \right\} J_0(k_\rho \rho) k_\rho^3 \, dk_\rho, \tag{28}$$

where $Res\{\,\}$ are the residues, $s_e$ are the poles of the excitation and $s_{p\pm}(k_\rho)$ are the OTF poles tending towards the SPP point at high wavenumbers as discussed in Section 3.1.3. Due to the conjugate symmetry of all the functions in this analysis, which originate from real-valued time domain expressions, it is convenient to work with just the upper half of the complex-frequency domain and later take twice the real part of this analytic representation in order to recover the full solution. In Eq. (27) the interference term $I(x, t)$ is the result of all the other poles and branch cuts of the OTF as discussed and shown in Fig 4.

## 4.1 1$^{st}$ order complex-frequency excitation

We now assume our waveform to be a 1$^{st}$ order complex-frequency excitation as in Eq. (4), which aims to excite the SPP response of the OTF (i.e. $s_e = s_{SPP}$). Approximating Eq. (25) for large wavenumbers, which contribute to super-resolution

$$S(\rho,\tau) \sim \sum_{s_p = s_{p\pm}, s_{SPP}} \int_k^\infty Res\left\{ \frac{e^{s\tau} u(\tau) J_0(k_\rho \rho) k_\rho^2 e^{-2dk_\rho}}{\left(s - s_{p+}(k_\rho)\right)\left(s - s_{p-}(k_\rho)\right)(s - s_{SPP})}, s_p \right\} dk_\rho, \tag{29}$$

where $\tau = \left(t - \frac{2d}{c}\right)$ is the retarded time, the sum indicates adding the symmetric and anti-symmetric mode contributions and we used the fact that at large wavenumbers just the $s_{p\pm}$ poles remain (all the others phantom-accumulate in the material resonances as discussed in section 3.1.3). The residues of the $s_{p\pm}(k_\rho)$ simple first order poles are

$$\begin{aligned} Res\left\{ \frac{e^{s\tau} u(\tau)}{\left(s - s_{p+}(k_\rho)\right)\left(s - s_{p-}(k_\rho)\right)(s - s_{SPP})}, s_{p\pm}(k_\rho) \right\} &= \frac{e^{s_{p\pm}(k_\rho)\tau} u(\tau)}{\left(s_{p\pm}(k_\rho) - s_{p\mp}(k_\rho)\right)\left(s_{p\pm}(k_\rho) - s_{SPP}\right)} \\ &= \frac{e^{s_{SPP}\tau} e^{\delta s_\pm(k_\rho)\tau} u(\tau)}{\left(s_{p\pm}(k_\rho) - s_{p\mp}(k_\rho)\right)\delta s_\pm(k_\rho)}, \end{aligned} \tag{30}$$

where we again note that we approximated the conjugate pole contribution $s_{p\pm}^*(k_\rho)$ to be negligible due to the large spectral distance to the positive SPP excitation point. For the excitation pole residue, we have

$$\begin{aligned} Res\left\{ \frac{e^{s\tau} u(\tau)}{\left(s - s_{p+}(k_\rho)\right)\left(s - s_{p-}(k_\rho)\right)(s - s_{SPP})}, s_{SPP} \right\} &= \frac{e^{s_{SPP}\tau} u(\tau)}{\left(s_{SPP} - s_{p+}(k_\rho)\right)\left(s_{SPP} - s_{p-}(k_\rho)\right)} \\ &= \frac{e^{s_{SPP}\tau} u(\tau)}{\delta s_+(k_\rho)\delta s_-(k_\rho)}. \end{aligned} \tag{31}$$

We can now use the expressions we derived for $\delta s_\pm$ in Eq. (20) for the causal perfect lens and poor-man’s lens separately.

### 4.1.1 Causal perfect lens $\hat{\varepsilon}(s_{SPP}) = -1, \hat{\mu}(s_{SPP}) = -1$

For the causal perfect lens, Eq. (20) reads $\delta s_\pm = \pm \frac{2e^{-k_\rho d}}{\varepsilon'(s_{SPP})}$ while $s_{p\pm}(k_\rho) - s_{p\mp}(k_\rho) = 2\delta s_\pm(k_\rho)$. Substituting Eq. (30) and (31) into (29), while noting that $\delta s_+(k_\rho) = -\delta s_-(k_\rho)$:

$$\begin{aligned} S(\rho,\tau) &\sim e^{s_{SPP}\tau} u(\tau) \int_k^\infty \left(e^{\delta s_+(k_\rho)\tau} + e^{\delta s_-(k_\rho)\tau} - 2\right) J_0(k_\rho \rho) k_\rho^2 \, dk_\rho \\ &\propto e^{s_{SPP}\tau} u(\tau) \int_k^\infty \sinh^2\left(\frac{\tau}{\varepsilon'(s_{SPP})} e^{-k_\rho d}\right) J_0(k_\rho \rho) k_\rho^2 \, dk_\rho, \end{aligned} \tag{32}$$

where the factor $e^{-2k_\rho d}$ in the integrand was cancelled out. We note that for small arguments of the hyperbolic sine function, the integral converges as $e^{-2k_\rho d}$ and the temporal pole decays as $\tau^2 e^{s_{SPP}\tau}$, exactly as predicted in Eq. (26). By defining the threshold of validity of this result for the small argument as unity of the absolute value $|\delta s_\pm \tau| \sim 1$, a relation between the maximal wavenumber $k_\rho = k_{max}$ contributing to the integral and therefore to the super-resolution at time $t$ is found to be

$$k_{max}^{(causal-perfect)}(\tau) \sim \frac{1}{d} \ln\left(\left|\frac{2\tau}{\hat{\varepsilon}'(s_{SPP})}\right|\right) u(\tau) = \frac{1}{d} \ln\left(\frac{\omega_{pe}^2 \tau}{4\sqrt{\omega_{0e}^2 + \frac{\omega_{pe}^2}{2} - \left(\frac{\gamma_e}{2}\right)^2}}\right) u(\tau), \tag{33}$$

where we used the result from Section 3.1.3

$$\hat{\varepsilon}'(s_{SPP}) = -\frac{4(2s_{SPP} + \gamma_e)}{\omega_{pe}^2} = -\frac{8i\sqrt{\omega_{0e}^2 + \frac{\omega_{pe}^2}{2} - \left(\frac{\gamma_e}{2}\right)^2}}{\omega_{pe}^2}, \tag{34}$$

which is a purely imaginary number. Eq (33) describes the spatial bandwidth of the superlens as a function of time, which is unbounded and may grow indefinitely, proving that perfect resolution is indeed possible in principle by using complex frequency excitations with causal materials. It is noted that the result is a priori derived only for large $k_\rho$, therefore the equation is not valid for small times when the resulting logarithm might even diverge to negative infinity.

These results suggest that different plane wave contributions, and particularly the evanescent waves, take increasingly longer time to build and show up in the field PSF of the image. We note that for faster accumulation of spatial bandwidth, as well as for fast arrival to the causal perfect lens regime, it is preferable to choose a material such that $|\hat{\varepsilon}'(s_{SPP})|$ is as small as possible, while keeping the $|s_{SPP}|$ frequency as low as possible. This suggests that for good operation a large distance between the pole and zero of the material is desirable, as can be seen on Fig. 3, which can be interpreted as high plasma frequency of the material. Additionally, since the entire amplitude of the FPSF decays exponentially with the decay rate $\gamma_e$, it is preferable to keep the SPP point as close to the imaginary oscillating line as possible, which means the Q-factor of the material resonance must be very large.

#### 4.1.2 Poor-man lens $\hat{\varepsilon}(s_{SPP}) = -1, \hat{\mu}(s_{SPP}) = 1$

For the poor-man scenario, Eq. (20) contains two different regimes. The first is the super-resolution regime that behaves exactly as the causal perfect lens with the symmetric and anti-symmetric poles both approaching the SPP point as $\pm\frac{2}{\hat{\varepsilon}'(s_{SPP})}e^{-k_\rho d}$, with the same physical mechanism and bounds as described in the previous section. However, there is a large enough $k_\rho$ for which the regime changes and $\delta s_\pm(k_\rho) \sim \frac{1}{\hat{\varepsilon}'(s_{SPP})}\left(\frac{s_{SPP}}{ck_\rho}\right)^2$, i.e. both poles converge to the SPP point with the same phase parallel to the constant imaginary (oscillatory) line (assuming SPP has a larger imaginary than real part, which is the high-Q case of interest). The cutoff wavenumber at which this happens is given by equating the absolute value of the terms above and using the Lambert function

$$k_c = -\frac{2}{d}W_{-1}\left(-\frac{d|s_{SPP}|}{2\sqrt{2}c}\right) \sim \frac{2}{d}\ln\left(\frac{2\sqrt{2}c}{d|s_{SPP}|}\right), \tag{35}$$

which requires $\frac{d|s_{SPP}|}{c} = dk_{SPP} < \frac{2\sqrt{2}}{e} \approx 1$ for a solution to exist. Substituting Eq. (30) and (31) into (29), while noting that this time $s_{p\pm}(k_\rho) - s_{p\mp}(k_\rho) = \pm\frac{4}{\hat{\varepsilon}'(s_{SPP})}e^{-k_\rho d}$:

$$S(\rho, \tau) \sim e^{s_{SPP}\tau}u(\tau)\int_k^\infty \frac{1 - e^{iB\tau}\left[\cos(A\tau) - \frac{iB}{A}\sin(A\tau)\right]}{A^2 - B^2}e^{-2k_\rho d}J_0(k_\rho \rho)k_\rho^2\, dk_\rho \tag{36}$$

where we used the fact $\hat{\varepsilon}'(s_{SPP})$ is imaginary (Eq. (34)) to define $A = \frac{2}{|\hat{\varepsilon}'(s_{SPP})|}e^{-k_\rho d}, B = \frac{1}{|\hat{\varepsilon}'(s_{SPP})|}\left(\frac{s_{SPP}}{ck_\rho}\right)^2$, and we note that for high Q material parameters of the lens $s_{SPP}$ is predominantly imaginary, therefore $B$ is approximately real. For $k_\rho > k_c$, $|B| > |A|$, and the numerator’s absolute value is bounded by the triangle inequality $\left|1 - e^{iB\tau}\left[\cos(A\tau) - \frac{iB}{A}\sin(A\tau)\right]\right| \leq \left|\frac{B}{A}\right| + 1$. The integrand of Eq. (36) is then bounded by $\frac{1+\left|\frac{B}{A}\right|}{\left|\frac{B}{A}\right|^2-1}J_0(k_\rho \rho)k_\rho^2 = \frac{1}{\left|\frac{B}{A}\right|-1}J_0(k_\rho \rho)k_\rho^2$ which vanishes for increasing values of $\left|\frac{B}{A}\right|$, i.e. for $k_\rho > k_c$, regardless of time. For $k_\rho < k_c$, the integrand can be expanded for small values of $|A\tau|, |B\tau| \ll 1$ to find $\frac{1-\left[1-\frac{\tau^2}{2}(A^2-B^2)\right]}{|A^2-B^2|}e^{-2k_\rho d}J_0(k_\rho \rho)k_\rho^2 = \frac{\tau^2}{2}e^{-2k_\rho d}J_0(k_\rho \rho)k_\rho^2$, decaying as a second order pole just like for the causal perfect lens. This means that the poor

man’s lens behaves like a causal perfect lens with increasing bandwidth with time, until reaching a bound determined by its geometry and material makeup as in Eq. (35)

$$k_{max}^{(poor-man's)}(\tau) \sim \min\left\{k_{max}^{(causal-perfect)}(\tau), k_c\right\}, \tag{37}$$

where we note that this cutoff wavenumber grows for increasingly thinner lenses. Equating Eqs. (33) and (35), the bandwidth of the poor man’s lens follows that of the causal-perfect lens up to the time $\tau_c = |\hat{\varepsilon}'(s_{SPP})|(k_c/k_{SPP})^2$,

$$\tau_c \sim |\hat{\varepsilon}'(s_{SPP})|(k_c/k_{SPP})^2, \tag{38}$$

which grows as the inverse square of the electrical thickness $k_{SPP}d$ (up to a logarithmic factor). Electrically thin poor man’s lenses therefore behave as causal-perfect lenses for correspondingly long times, as will be shown in more detail ahead.

## 4.2 $n^{th}$ order complex-frequency excitation

For higher order poles the residue calculation becomes more difficult, as it involves $n^{th}$ order derivatives of the integrand. Instead, it is simpler to use the truncated waveform in Eq. (8), which does not have poles per se (it has zeros at the same location of the poles) but the energy of the excitation is still concentrated at the point where the pole would be if the waveform had not been truncated. Since the observation time is arbitrary, we may choose $\tau = T^+$, which is an infinitesimal time after the pulse excitation targeting the SPP ($s_e = s_{SPP}$) was turned off, and before the system could have time for a meaningful reaction. The advantage of this method is that it allows us to bypass the cumbersome *n*-th order differentiation that will be required for the *n*-th order SPP pole, while avoiding the turn-off dynamics which is of no interest here. The only residues of Eq. (28) are now $s_{p\pm}(k_\rho)$, which are simple first order poles:

$$\begin{aligned}
Res&\left\{\frac{e^{s_{SPP}\tau}u(\tau)\left(e^{(s-s_{SPP})\tau} - \sum_{j=0}^{n-1}\frac{\tau^j}{j!}(s-s_{SPP})^j\right)}{\left(s-s_{p+}(k_\rho)\right)\left(s-s_{p-}(k_\rho)\right)(s-s_{SPP})^n}, s_{p\pm}(k_\rho)\right\} \\
&= \frac{e^{s_{SPP}\tau}u(\tau)\left(e^{\delta s_{\pm}(k_\rho)\tau} - \sum_{j=0}^{n-1}\frac{\tau^j}{j!}\left(\delta s_{\pm}(k_\rho)\right)^j\right)}{\left(s_{p\pm}(k_\rho) - s_{p\mp}(k_\rho)\right)\left(\delta s_{\pm}(k_\rho)\right)^n} \\
&\propto \frac{e^{s_{SPP}\tau}u(\tau)}{\left(s_{p\pm}(k_\rho) - s_{p\mp}(k_\rho)\right)}\sum_{j=n}^{\infty}\frac{\tau^j}{j!}\left(\delta s_{\pm}(k_\rho)\right)^{j-n} \\
&= \frac{e^{s_{SPP}\tau}u(\tau)}{\left(s_{p\pm}(k_\rho) - s_{p\mp}(k_\rho)\right)}\sum_{j=0}^{\infty}\frac{\tau^{(j+n)}}{(j+n)!}\left(\delta s_{\pm}(k_\rho)\right)^j,
\end{aligned} \tag{39}$$

where we used the Taylor series $e^{\delta s_{\pm}(k_\rho)\tau} = \sum_{j=0}^{\infty}\frac{\tau^j}{j!}\left(\delta s_{\pm}(k_\rho)\right)^j$. The sum of the residues can be substituted back into Eq. (28):

$$S(\rho,\tau) \sim e^{s_{SPP}\tau}u(\tau)\sum_{j=0}^{\infty}\frac{\tau^{(j+n)}}{(j+n)!}\int_k^{\infty}\left[\frac{\left(\delta s_+(k_\rho)\right)^j - \left(\delta s_-(k_\rho)\right)^j}{\left(s_{p+}(k_\rho) - s_{p-}(k_\rho)\right)}\right]e^{-2k_\rho d}J_0(k_\rho\rho)k_\rho^2\,dk_\rho. \tag{40}$$

For the causal perfect lens where the leading order of Eq. (20) has opposite sign of $\delta s_{\pm}$, so the leading order of Eq. (40) occurs at j=1, where the integral decays as $e^{-2k_\rho d}$ and the temporal signal decays as an n+2 order pole $\tau^{n+1}e^{s_{SPP}\tau}$, as expected from Eq. (26). We note that here too the threshold of the small argument solution adheres to the same expression $|\delta s_{\pm}(k_\rho)\tau| \approx 1$, which results in the same bounds on the time-dependent spatial bandwidth as was derived for the $1^{st}$ order solutions in Eq. (33). It is however noted that higher order poles concentrate the energy more narrowly in the SPP point, which will result in less interference. This was recently discussed in [27], although they refer to interference as ‘noise’. For the poor-man’s lens we substitute $\delta s_{\pm}(k_\rho) \sim \pm \frac{2}{\hat{\varepsilon}'(s_{SPP})} e^{-k_\rho d} + \frac{1}{\hat{\varepsilon}'(s_{SPP})} \left(\frac{s_{SPP}}{c k_\rho}\right)^2$ into Eq. (40), with the leading term again at j=1 producing a similar result to Eq. (36).

### 4.3 Pulsed carrier excitation

Consider a pulse of length *T* and carrier frequency $\omega_0$ corresponding to the imaginary (oscillatory) part of the SPP complex-frequency. We may expand it by

$$
\begin{aligned}
sin(\omega_0 t)\, u(t)u(T-t) &= e^{\alpha t} e^{-\alpha t} sin(\omega_0 t)\, u(t)u(T-t) = \sum_{n=0}^{\infty} \frac{\alpha^n}{n!} e^{-\alpha t} t^n sin(\omega_0 t)\, u(t)u(T-t) \\
&= \sum_{n=0}^{\infty} \frac{\alpha^n}{n!\, P_{n+1}}\, p_{n+1}(t,T).
\end{aligned}
\tag{41}
$$

where we identified the $n^{th}$ order normalization constant as in Eq. (6), the truncated temporal complex-frequency excitation as in Eq. (8) and it is noted that $\alpha$ is completely arbitrary (since it will eventually cancel with the $\alpha$ of $p_n(t,T)$). This is a powerful decomposition tool, which proves that turning off the pulse triggers all system poles, as was observed before [20]. The energy of the pulse is concentrated roughly (due to conjugate crosstalk at small *T*) along the imaginary line of constant oscillation frequency $\omega_0$. Since the truncated pulse triggers all *n* orders of complex frequency excitations, and since each of those will couple to the SPP pole of the lens, it will create a superposition of the responses derived in Eq. (40), all containing the same super-resolution limit as in Eq. (33).

## 5. Asymptotic expressions for the space-time point spread function

Since the FPSF narrows with time, as shown in the previous section, it is impossible to use temporally matched filters, integrating the energy over all time for detection. Instead, one is left to rely on the instantaneous measurement of the FPSF right before the image decays into noise (and when it is sharpest). For this reason, we derive the peak amplitude of the FPSF under complex frequency excitation. By changing the order of integration in Eq. (14), and since we are interested in peak SNR, it is sufficient to look at the FPSF at the origin of the radial coordinate $\rho = 0$:

$$
E_{PSF}(0,t) = \frac{1}{8\pi^2\varepsilon_0} \int_0^{\infty} \left[ \int_{-i\infty}^{i\infty} \frac{T_p(k_\rho,s)}{k_z(k_\rho,s)} e^{ik_z(k_\rho,s)d} \hat{p}(s) e^{st} ds \right] k_\rho^3 dk_\rho.
\tag{42}
$$

Since we know that the dipole spectrum $\hat{p}(s)$ is that of a truncated complex frequency excitation as in Eq. (8), we know the spectral energy is concentrated at the SPP point. We also know that the symmetric and antisymmetric poles $s_{p\pm}(k_\rho)$ are approaching that point at high values of $k_\rho$ as in Eq. (20), which means that the simple first order residues at those points contribute the most to the spectral integral:

$$
\begin{aligned}
E_{PSF}(0,t) &\approx S(0,\tau) \\
&= \frac{1}{8\pi^2\varepsilon_0} \int_0^{\infty} \sum_{s_p = s_{p\pm}(k_\rho), s_{p\pm}^*(k_\rho)} 2\pi i Res \left\{ \frac{T_p(k_\rho,s)}{k_z(k_\rho,s)} e^{ik_z(k_\rho,s)d} \hat{p}(s) e^{s\tau} u(\tau), s_p \right\} k_\rho^3 dk_\rho \\
&= \frac{1}{\pi\varepsilon_0} \int_0^{\infty} \sum_{s_p = s_{p\pm}(k_\rho), s_{p\pm}^*(k_\rho)} \left. \frac{i q_z(k_\rho,s) e^{i[q_z(k_\rho,s)+k_z(k_\rho,s)]d} \varepsilon(s) \hat{p}(s) e^{s\tau} u(\tau)}{\left(e^{2iq_z(k_\rho,s)d} - 1\right) \frac{\partial}{\partial s}\left[D_{\pm}(k_\rho,s)\right] D_{\mp}(k_\rho,s)} \right|_{s_p} k_\rho^3 dk_\rho,
\end{aligned}
\tag{43}
$$

where we used the definitions in Eq. (17), switched to retarded time $\tau$ and are using the derivative formula for simple first order poles. Since we are interested in the super-resolution regime, $k_\rho \gg \left|\frac{s_{SPP}}{c}\right|$, the approximations at large momentum values are appropriate: $k_z(k_\rho,s) \sim q_z(k_\rho,s) \sim ik_\rho$, $\frac{\partial}{\partial s}\left[D_{\pm}(k_\rho,s)\right] \sim \frac{\partial D_{\mp}}{\partial \hat{\varepsilon}} \frac{d\hat{\varepsilon}}{ds} \sim \mp ik_\rho \hat{\varepsilon}'(s)$, $D_{+}(k_\rho,s) \sim -ik_\rho \left(\tanh\left(\frac{k_\rho d}{2}\right) + \hat{\varepsilon}(s)\right)$, $D_{-}(k_\rho,s) \sim ik_\rho \left(\coth\left(\frac{k_\rho d}{2}\right) + \hat{\varepsilon}(s)\right)$, $\left(e^{2iq_z(k_\rho,s)d} - 1\right) \sim -1$, leaving us with:

$$
\begin{aligned}
S(0,\tau) &\approx \frac{i}{\pi\varepsilon_0}\int_0^\infty \sum_{s_p=s_{p\pm}(k_\rho),s_{p\pm}^*(k_\rho)} \left.\frac{\pm\hat{\varepsilon}(s)\hat{p}(s)e^{s\tau}u(\tau)}{\hat{\varepsilon}'(s)D_\mp(k_\rho,s)}\right|_{s_p} e^{-2k_\rho d}k_\rho^3 dk_\rho \\
&= \frac{2}{\pi\varepsilon_0}\int_0^\infty \sum_{s_p=s_{p\pm}(k_\rho)} \left.\frac{\pm i\varepsilon(s)\hat{p}(s)e^{s\tau}u(\tau)}{\hat{\varepsilon}'(s)D_\mp(k_\rho,s)}\right|_{s_p} e^{-2k_\rho d}k_\rho^3 dk_\rho\,,
\end{aligned}
\tag{44}
$$

where we used the symmetric conjugate property of the poles to rewrite the expressions using their analytic representation which allows us to work in the upper half plane alone. Taking the real part of Eq. (44) and subsequent derivations allows retrieving the temporal solution, while the absolute value provides an expression for the envelope. We note that at the poles $D_\pm\left(k_\rho,s_{p\pm}(k_\rho)\right)$ equates to zero, which allows us to rewrite in the large momentum limit $\hat{\varepsilon}\left(s_{p+}(k_\rho)\right) = -\tanh\left(\frac{k_\rho d}{2}\right), \varepsilon\left(s_{p-}(k_\rho)\right) = -\coth\left(\frac{k_\rho d}{2}\right)$, which means $D_+\left(k_\rho,s_{p-}(k_\rho)\right) \approx -ik_\rho\left[\tanh\left(\frac{k_\rho d}{2}\right) - \coth\left(\frac{k_\rho d}{2}\right)\right] = \frac{2ik_\rho}{\sinh(k_\rho d)} = \frac{ik_\rho}{\sinh\left(\frac{k_\rho d}{2}\right)\cosh\left(\frac{k_\rho d}{2}\right)} \approx D_-\left(k_\rho,s_{p+}(k_\rho)\right)$, resulting in:

$$
\begin{aligned}
S(0,\tau) &\approx \frac{2}{\pi\varepsilon_0}\int_0^\infty \sum_{s_p=s_{p\pm}(k_\rho)} \left.\frac{\pm\hat{\varepsilon}(s)\sinh\left(\frac{k_\rho d}{2}\right)\cosh\left(\frac{k_\rho d}{2}\right)\hat{p}(s)e^{s\tau}u(\tau)}{\hat{\varepsilon}'(s)}\right|_{s_p} e^{-2k_\rho d}k_\rho^2 dk_\rho \\
&= \frac{-2u(\tau)}{\pi\varepsilon_0}\int_0^\infty \left[\frac{\sinh^2\left(\frac{k_\rho d}{2}\right)}{\hat{\varepsilon}'\left(s_{p+}(k_\rho)\right)}\hat{p}\left(s_{p+}(k_\rho)\right)e^{s_{p+}(k_\rho)\tau}\right. \\
&\quad \left. - \frac{\cosh^2\left(\frac{k_\rho d}{2}\right)}{\hat{\varepsilon}'\left(s_{p-}(k_\rho)\right)}\hat{p}\left(s_{p-}(k_\rho)\right)e^{s_{p-}(k_\rho)\tau}\right] e^{-2k_\rho d}k_\rho^2 dk_\rho \\
&\approx \frac{-u(\tau)}{2\pi\varepsilon_0}\frac{e^{s_{SPP}\tau}}{\hat{\varepsilon}'(s_{SPP})}\int_0^\infty \left[\hat{p}\left(s_{p+}(k_\rho)\right)e^{\delta s_+(k_\rho)\tau} - \hat{p}\left(s_{p-}(k_\rho)\right)e^{\delta s_-(k_\rho)\tau}\right] e^{-k_\rho d}k_\rho^2 dk_\rho,
\end{aligned}
\tag{45}
$$

where $\hat{\varepsilon}'\left(s_{p+}(k_\rho)\right) \approx \hat{\varepsilon}'(s_{SPP})$ and $\sinh^2\left(\frac{k_\rho d}{2}\right) \sim \cosh^2\left(\frac{k_\rho d}{2}\right) \sim \frac{1}{4}e^{k_\rho d}$. Using the expression for the truncated pulse in Eq. (8) evaluated at $\tau = T^+$ and assuming the oscillatory part of the SPP point to be high (sometimes referred to as rotating wave approximation):

$$
\hat{p}\left(s_{p\pm}(k_\rho)\right)e^{\delta s_\pm(k_\rho)\tau} = \hat{p}_n(s_{p\pm}(k_\rho),\tau)e^{\delta s_\pm(k_\rho)\tau} \approx P_n\frac{(n-1)!}{2i}\left[\frac{e^{\delta s_\pm(k_\rho)\tau} - \sum_{j=0}^{n-1}\frac{\left(\delta s_\pm(k_\rho)\tau\right)^j}{j!}}{(\delta s_\pm)^n}\right],
\tag{46}
$$

which allows writing:

$$
\hat{p}\left(s_{p+}(k_\rho)\right)e^{\delta s_+(k_\rho)\tau} - \hat{p}\left(s_{p-}(k_\rho)\right)e^{\delta s_-(k_\rho)\tau} = P_n\frac{(n-1)!}{2i}\tau^n\sum_{j=0}^{\infty}\frac{\left[\left(\delta s_+(k_\rho)\right)^j - \left(\delta s_-(k_\rho)\right)^j\right]\tau^j}{(j+n)!}.
\tag{47}
$$

## 5.1 PSF peak of the causal-perfect superlens

Eq. (47) can be simplified by substituting the causal-perfect approximation from Eq. (20) $\delta s_\pm(k_\rho) \sim \pm\frac{2}{\hat{\varepsilon}'(s_{SPP})}e^{-k_\rho d}$, which forces only the odd terms in the series to survive, reducing the integral in Eq. (45) to

$$
\begin{aligned}
S_n(0,\tau) &\approx \frac{-P_n u(\tau)(n-1)!\,\tau^n}{2\pi\varepsilon_0} \frac{e^{s_{SPP}\tau}}{i\hat{\varepsilon}'(s_{SPP})} \int_0^\infty \left[ \sum_{j=0}^{\infty} \frac{\left(\delta s_+(k_\rho)\tau\right)^j}{(j+n)!} \right] e^{-k_\rho d} k_\rho^2 dk_\rho \\
&= \frac{-P_n u(\tau)(n-1)!\,\tau^n}{2\pi\varepsilon_0} \frac{e^{s_{SPP}\tau}}{i\hat{\varepsilon}'(s_{SPP})} \sum_{j=1}^{\infty} \frac{\left(\frac{2\tau}{\hat{\varepsilon}'(s_{SPP})}\right)^{2j-1}}{(2j+n-1)!} \int_0^\infty e^{-2jk_\rho d} k_\rho^2 dk_\rho \\
&= \frac{P_n u(\tau)(n-1)!\,\tau^{n-1}}{16\pi\varepsilon_0 d^3} i e^{s_{SPP}\tau} \sum_{j=1}^{\infty} \frac{(-1)^j \left(\frac{2\tau}{|\hat{\varepsilon}'(s_{SPP})|}\right)^{2j}}{j^3(2j+n-1)!} \\
&= i \frac{2^{n-4}(n-1)!\,\mathcal{P}}{\sqrt{(2n-2)!}\,\pi\varepsilon_0 d^3} e^{i\Omega \mathcal{t}} \mathcal{t}^{n-1} e^{-\mathcal{t}} u(\mathcal{t}) \sum_{j=1}^{\infty} \frac{(-1)^j (\mathbb{q}\mathcal{t})^{2j}}{j^3(2j+n-1)!}.
\end{aligned}
\tag{48}
$$

where we used the fact $\hat{\varepsilon}'(s_{SPP})$ is a purely negative imaginary number as in Eq. (34), the solution to the integral $\int_0^\infty e^{-2jk_\rho d} k_\rho^2 dk_\rho = \frac{1}{4(jd)^3}$ and Eq. (6) for the energy normalization factor. In addition, it is convenient to define the dimensionless retarded time $\mathcal{t} \equiv \frac{\gamma_e \tau}{2}$ , lens quality factor $\mathbb{q} \equiv \frac{4}{|\varepsilon'(s_{\mathrm{SPP}})|\gamma_e} = \frac{\omega_{pe}^2}{2\gamma_e \omega_{\mathrm{SPP}}}$, excitation frequency $\Omega \equiv \frac{2Im\{s_{SPP}\}}{\gamma_e}$ and $\mathcal{P} \equiv P\sqrt{\gamma_e/2}$.

Eq. (48) is a series solution to FPSF peak value as a function of retarded time, which scales as the square root of the material losses due to the normalized dipole energy constraint, where higher losses lead to higher peak amplitude to deliver the same energy over a shorter period of time. Finding closed form analytical solutions of the series can be achieved by splitting it into two regimes. For $\mathbb{q}\mathcal{t} \ll 1$, we can simply take the first term of the series, revealing that the pulse can be approximated as $\tau^{n+1} e^{-\frac{\gamma_e}{2}\tau}$ with the peak occurring at time $\frac{2(n+1)}{\gamma_e}$. However, in this regime, the signal portion of the FPSF becomes small and the interference term in Eq. (27) begins dominating the FPSF, meaning it has little practical use. Instead, we focus on the regime where the superlens is active $(\mathbb{q}\mathcal{t} \gg 1)$ and the signal is stronger than the interference. We can rewrite the sum in Eq. (48) as a contour integral:

$$
\sum_{j=1}^{\infty} \frac{(-1)^j (\mathbb{q}\mathcal{t})^{2j}}{j^3(2j+n-1)!} = \frac{-1}{2\pi i} \int_{c-i\infty}^{c+i\infty} \frac{\pi}{\sin(\pi s)} \frac{(\mathbb{q}\mathcal{t})^{2s}}{s^3 \Gamma(2s+n)} ds, \tag{49}
$$

where $0<c<1$, $\Gamma$ is the Gamma function and the minus sign is due to the contour being closed on the right side of the complex plane, where the only poles are those of the sin function. Since all these poles are simple at $s=j$ with residue $(-1)^j$, and since no other poles exist, the sum is fully reconstructed. In order to evaluate the asymptotic expression for the sum when $\mathbb{q}\mathcal{t} = \left|\frac{2\tau}{\hat{\varepsilon}'(s_{SPP})}\right| \gg 1$, we choose to close the contour on the left-hand side, where s has a negative real part and so $(\mathbb{q}\mathcal{t})^{2s}$ is a fast-decaying function. On the left side there is a $4^{\mathrm{th}}$ order pole at $s=0$, and other poles at larger (negative) integer values of s that would contribute less (and some would be cancelled by the zeros from the Gamma function). The approximate solution is therefore the residue at $s=0$. We can expand the numerator and denominators of Eq. (49) in Taylor series $\frac{\pi}{\sin(\pi s)s^3} \sim \frac{1}{s^4}\left(1 + \frac{\pi^2}{6}s^2\right)$. Considering the $4^{\mathrm{th}}$ order expansion (by converting to an exponent of ln) of $(\mathbb{q}\mathcal{t})^{2s}$ and the inverse Gamma function we arrive at:

$$
S_n(0,\mathcal{t}) \approx \frac{-i\mathcal{P}}{\pi\varepsilon_0 d^3} \frac{2^{n-4}}{\sqrt{(2n-2)!}} \mathbb{L}_n(\mathbb{q}\mathcal{t}) e^{i\Omega\mathcal{t}} \mathcal{t}^{n-1} e^{-\mathcal{t}}\, u(\mathcal{t}), \tag{50}
$$

where we defined the slowly varying temporal function:

$$
\begin{aligned}
\mathbb{L}_n(\mathbb{q}\mathcal{t}) = &\left[ \frac{4}{3}\ln^3(\mathbb{q}\mathcal{t}) - 4\psi_0(n)\ln^2(\mathbb{q}\mathcal{t}) + \left( 4\left(\psi_0(n)^2 - \psi_1(n)\right) + \frac{\pi^2}{3} \right) \ln(\mathbb{q}\mathcal{t}) \right. \\
&\left. - \left( \frac{4}{3}\psi_0(n)^3 - 4\psi_0(n)\psi_1(n) + \frac{4}{3}\psi_2(n) + \frac{\pi^2}{3}\psi_0(n) \right) \right],
\end{aligned}
\tag{51}
$$

where $\psi_m(z) = \frac{d^{m+1}}{dz^{m+1}} \ln(\Gamma(z))$ is the polygamma function. It is instructive to convert the field PSF into the standard PSF with units of $1/m^2$

$$PSF_n(\rho, \mathcal{t}) = |\pi \varepsilon_0 d^2 S_n(\rho, \mathcal{t})/\mathcal{P}|^2. \tag{52}$$

Eq. (52) is compared in Fig. 5 with numerical solutions of the integral in Eq. (42), showing very good agreement for SiC-like material parameters. The solutions deviate at low times with lower lens quality factors $\mathbb{q}$ as expected from the asymptotic solution. We note that due to the exponentially decaying nature of the PSF in time, the numerical results run into floating point numeric noise, as seen for the n=1 case.

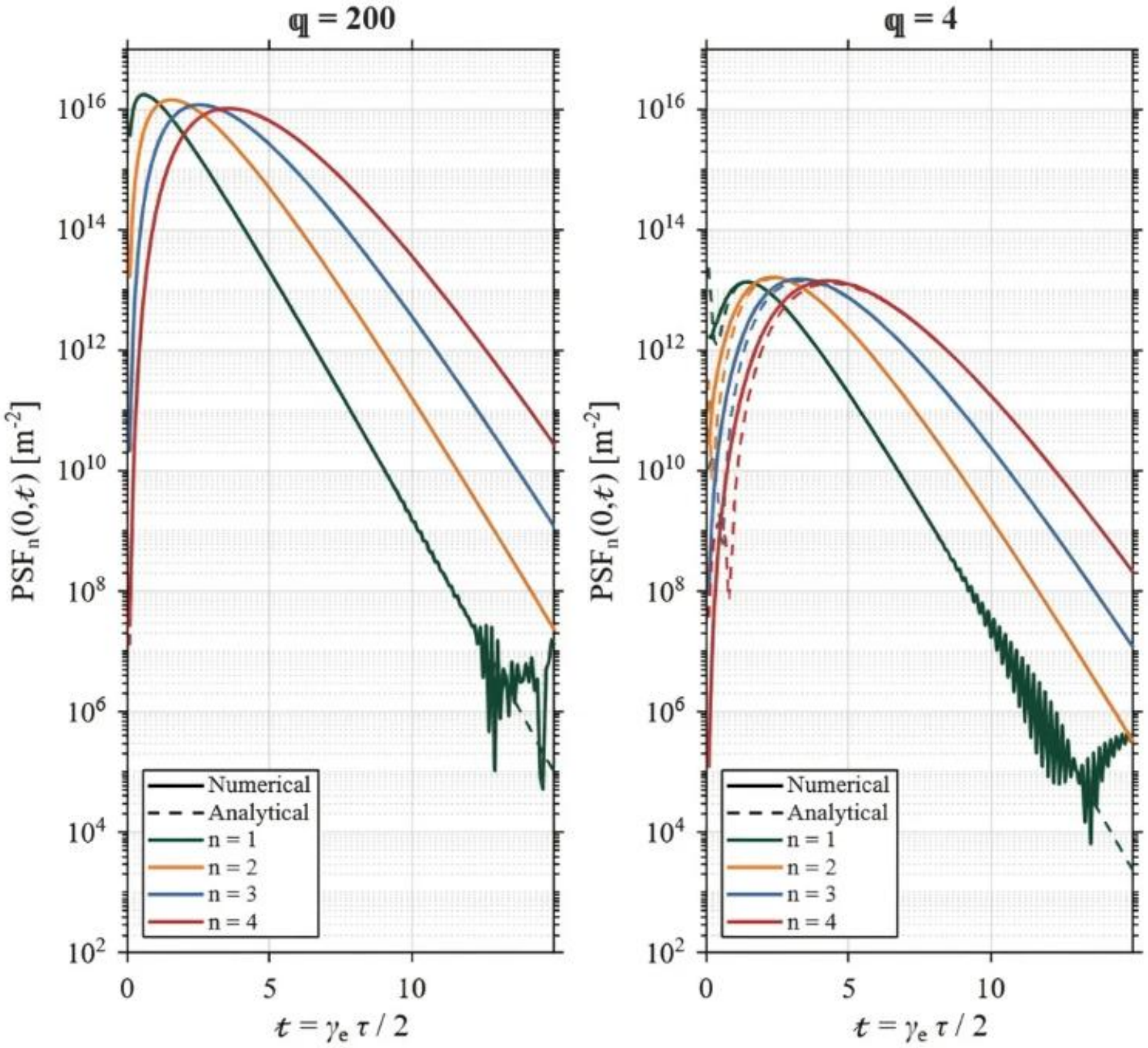

*Figure 5: Comparison between analytical and numerical temporal peak PSF of a lens of thickness $d = 100nm$, excited by complex frequency wave of order n and integrated dipole moment $\mathcal{P} = 1[C \times m]$, under high and low lens quality factors $\mathbb{q}$ (derived from material parameters in units of rad/s: $\omega_{0e} = 1.5 \times 10^{14}$, $\omega_{0m} = 0.5 \times 10^{14}$, $\omega_{pe} = 6 \times 10^{14}$, $\gamma_e = \gamma_m = 2 \times 10^{12}$).*

## 5.2 Space-time PSF of the causal-perfect superlens

In the previous sections we derived the signal portion of the peak FPSF in Eq. (27). We can repeat the exact steps by considering the space coordinate and adding it back to Eq. (42), thus reintroducing the Bessel function that appeared in Eq. (14):

$$E_{PSF}(\rho, t) = \frac{1}{8\pi^2 \varepsilon_0} \int_0^\infty \left[ \int_{-i\infty}^{i\infty} \frac{T_p(k_\rho, s)}{k_z(k_\rho, s)} e^{i k_z(k_\rho, s) d} \hat{p}(s) e^{st} ds \right] J_0(k_\rho \rho) k_\rho^3 dk_\rho. \tag{53}$$

Following the exact same steps as in Eq. (43)-(48), we arrive at the modified Eq. (48):

$$S_n(\rho, \tau) \approx \frac{-P_n u(\tau)(n-1)!\, \tau^n}{2\pi\varepsilon_0} \frac{e^{s_{SPP}\tau}}{i\hat{\varepsilon}'(s_{SPP})} \sum_{j=1}^{\infty} \frac{\left( \frac{2\tau}{\hat{\varepsilon}'(s_{SPP})} \right)^{2j-1}}{(2j+n-1)!} \int_0^\infty e^{-2jk_\rho d} J_0(k_\rho \rho) k_\rho^2 dk_\rho. \tag{54}$$

We can write the Bessel function as a Taylor series and integrate the terms separately:

$$\begin{aligned}
S_n(\rho, \tau) &\approx \frac{P_n u(\tau)(n-1)!\, \tau^n}{2\pi\varepsilon_0} \frac{e^{s_{SPP}\tau}}{i\hat{\varepsilon}'(s_{SPP})} \sum_{j=1}^{\infty} \sum_{m=0}^{\infty} \frac{i(-1)^j (\mathbb{q}\mathcal{t})^{2j-1}}{(2j+n-1)!} \frac{(-1)^m \rho^{2m}}{2^{2m}(m!)^2} \int_0^\infty e^{-2jk_\rho d} k_\rho^{2m+2} dk_\rho \\
&= \frac{P_n u(\tau)(n-1)!\, \tau^n}{2\pi\varepsilon_0} \frac{e^{s_{SPP}\tau}}{\hat{\varepsilon}'(s_{SPP})} \sum_{j=1}^{\infty} \sum_{m=0}^{\infty} \frac{(-1)^j (\mathbb{q}\mathcal{t})^{2j-1}}{(2j+n-1)!} \frac{(-1)^m \rho^{2m} (2m+2)!}{2^{2m}(m!)^2 (2jd)^{2m+3}} \\
&= \frac{P_n u(\tau)(n-1)!\, \tau^n}{2\pi\varepsilon_0} \frac{e^{s_{SPP}\tau}}{\hat{\varepsilon}'(s_{SPP})} \sum_{j=1}^{\infty} \frac{(-1)^j (\mathbb{q}\mathcal{t})^{2j-1}}{(2j+n-1)!\, 4j^3 d^3} \frac{1 - \frac{1}{2}\left( \frac{\rho}{2jd} \right)^2}{\left( 1 + \left( \frac{\rho}{2jd} \right)^2 \right)^{\frac{5}{2}}},
\end{aligned} \tag{55}$$

and we can use the same contour integration method to find an asymptotic approximation to the series, producing:

$$S_n(\mathcal{r}, \mathcal{t}) \approx \frac{-2^{n-4} \mathcal{P}}{\sqrt{(2n-2)!}\, \pi\varepsilon_0 d^3} i e^{i\Omega \mathcal{t}} \mathcal{t}^{n-1} e^{-\mathcal{t}} \mathbb{L}_n(\mathcal{r}, \mathbb{q}\mathcal{t}) u(\mathcal{t}) \tag{56}$$

where the spatial dependence is entirely encapsulated by the function:

$$\begin{aligned}
\mathbb{L}_n(\mathcal{r}, \mathbb{q}\mathcal{t}) &= \mathbb{L}_n(\mathcal{k}(\mathbb{q}\mathcal{t}), \mathcal{r}) \\
&= J_0(\mathcal{k}\mathcal{r}) \left[ l_n^{(2)} \mathcal{k}^2 + l_n^{(1)} \mathcal{k} + l_n^{(0)} \left( 1 - \frac{\mathcal{k}^2 \mathcal{r}^2}{2} \right) \right] + J_1(\mathcal{k}\mathcal{r}) \left[ \frac{4\mathcal{k}^2}{\mathcal{r}} - \frac{l_n^{(1)}}{2} \mathcal{k}^2 \mathcal{r} - \frac{3 l_n^{(0)}}{2} \mathcal{k}\mathcal{r} \right] \\
&\quad - \frac{2\pi\mathcal{k}}{\mathcal{r}^2} \left[ J_1(\mathcal{k}\mathcal{r}) H_0(\mathcal{k}\mathcal{r}) - J_0(\mathcal{k}\mathcal{r}) H_1(\mathcal{k}\mathcal{r}) \right]
\end{aligned} \tag{57}$$

where we defined the dimensionless variables $\mathcal{r} = \rho/d$ and $\mathcal{k} = \ln(\mathbb{q}\mathcal{t})$, $H_n$ are the Struve functions and the constants are given by:

$$\begin{gathered}
l_n^{(0)} = -\left( \frac{4}{3} \psi_0(n)^3 - 4\psi_0(n)\psi_1(n) + \frac{4}{3} \psi_2(n) + \frac{\pi^2}{3} \psi_0(n) \right) \\
l_n^{(1)} = 4\left( \psi_0(n)^2 - \psi_1(n) \right) + \frac{\pi^2}{3} \\
l_n^{(2)} = -4\psi_0(n),
\end{gathered} \tag{58}$$

where $\psi_n$ are the polygamma functions. The analytical solution of Eq. (57) is compared against the numerical solution of the integral in Eq. (42) as shown in Fig. 6, using the same parameters as in Fig. 5. It can be seen that the analytical solutions deviate more for increasing values of the radial distance $\mathcal{r}$, increasing excitation order n, and decreasing lens quality factor $\mathbb{q}$. The best result is achieved for n=1 and n=2, which can be expected due to the fact that for these values the integrand in Eq. (49) does not have any other poles on the left-hand side of the complex-frequency plane, meaning the asymptotic expansion is particularly accurate.

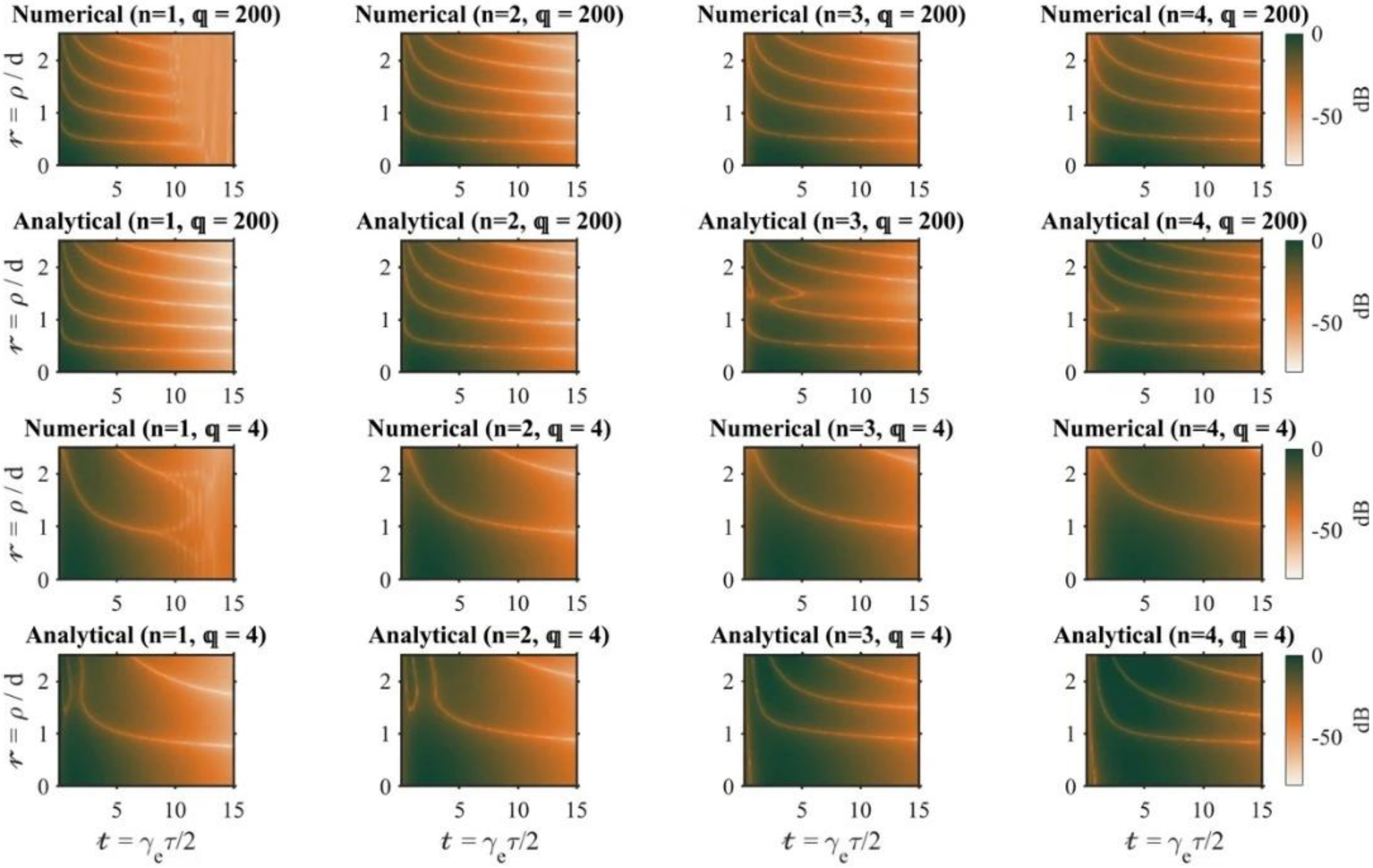

*Figure 6: Comparison of analytical versus numerical normalized PSF as a function of spacetime for a lens of thickness $d = 100nm$ and various excitation orders n, while using high or low lens quality factors $\mathbb{q}$ (derived from material parameters in units of rad/s: $\omega_{0e} = 1.5 \times 10^{14}$, $\omega_{0m} = 0.5 \times 10^{14}$, $\omega_{pe} = 6 \times 10^{14}$, $\gamma_e = \gamma_m = 2 \times 10^{12}$).*

## 5.3 Space-time PSF of the poor-man’s superlens

In the previous sections we have assumed a causal-perfect lens, which allowed for simple closed form solutions. For the poor man’s lens, we repeat the derivation of the previous sections by substituting the modified form of Eq. (20) into Eq. (47). Using the Binomial expansion,

$$
\begin{aligned}
\left(\delta s_+(k_\rho)\right)^j - \left(\delta s_-(k_\rho)\right)^j &= (A + B)^j - (-A + B)^j = \sum_{m=0}^{j} \binom{j}{m} (B)^m [A^{j-m} - (-A)^{j-m}] \\
&= 2 \sum_{\substack{m=0 \\ (j-m)\ is\ odd}}^{j} \binom{j}{m} B^m A^{j-m},
\end{aligned}
\tag{59}
$$

where $A = \frac{2}{\hat{\varepsilon}'(s_{SPP})} e^{-k_\rho d}$ and $B = \frac{1}{\hat{\varepsilon}'(s_{SPP})} \left(\frac{s_{SPP}}{ck_\rho}\right)^2$. Substituting Eq. (59) into Eq. (47) and (45) allows the derivation of the poor-man’s equivalent to Eq. (54) by substituting $j - m = 2l - 1$:

$$
\begin{aligned}
&S_n(\rho, \tau) \\
&\approx \frac{-P_n u(\tau)(n-1)!\, \tau^n e^{s_{SPP}\tau}}{2\pi i \varepsilon_0} \sum_{m=0}^{\infty} \sum_{l=1}^{\infty} \frac{\binom{2l+m-1}{m} \tau^{2l+m-1} 2^{2l-1}}{(2l+m+n-1)! \left(\hat{\varepsilon}'(s_{SPP})\right)^{2l+m}} \left(\frac{s_{SPP}}{c}\right)^{2m} \int_0^{\infty} e^{-2lk_\rho d} J_0(k_\rho \rho) k_\rho^{2-2m}
\end{aligned}
\tag{60}
$$

which reduces to Eq. (54) for m=0. The first poor-man’s correction term is given by the element with m=1, which can be evaluated explicitly as

$$S_{n,m=1}(\rho,\tau) \approx \frac{-P_n u(\tau)(n-1)!\,\tau^n e^{s_{SPP}\tau}}{2\pi\varepsilon_0|\hat{\varepsilon}'(s_{SPP})|}\left(\frac{s_{SPP}}{c}\right)^2 \sum_{l=1}^{\infty} \frac{(-1)^l\left(\frac{2\tau}{|\hat{\varepsilon}'(s_{SPP})|}\right)^{2l}}{(2l+n)!}\frac{l}{\sqrt{4(ld)^2+\rho^2}}. \tag{61}$$

At the FPSF peak ($\rho = 0$) and first excitation order (n=1), the sum in Eq. (61) can be identified as a Taylor series

$$S_{n=1,m=1}(0,\mathcal{t}) \approx \frac{\mathcal{P}e^{i\Omega \mathcal{t}}e^{-\mathcal{t}}}{4\pi d\varepsilon_0}\left(\frac{s_{SPP}}{c}\right)^2[\mathbb{q}\mathcal{t} - sin(\mathbb{q}\mathcal{t})]. \tag{62}$$

The ratio between Eq. (62) and the m=0 contribution in Eq. (56), evaluated at the first excitation order n=1, is thus

$$\left|\frac{S_{n=1,m=1}(0,\mathcal{t})}{S_{n=1,m=0}(0,\mathcal{t})}\right| \sim \left|\frac{3}{2}\left(\frac{ds_{SPP}}{c}\right)^2\frac{\mathbb{q}\mathcal{t}}{\ln^3(\mathbb{q}\mathcal{t})}\right|, \tag{63}$$

which suggests that the poor man’s PSF peak is adequately described by the causal-perfect asymptotic solutions for times such that $\left|\frac{3}{2}\left(\frac{ds_{SPP}}{c}\right)^2\frac{\mathbb{q}\mathcal{t}}{\ln^3(\mathbb{q}\mathcal{t})}\right| \ll 1$. At larger times, the correction term m=1 becomes dominant. However, the condition can be satisfied at any time given sufficiently thin lenses, where $\left|\frac{ds_{SPP}}{c}\right|^2 \ll \left|\frac{2}{3}\frac{\ln^3(\mathbb{q}\mathcal{t})}{\mathbb{q}\mathcal{t}}\right|$. Similar conclusions apply to higher excitation orders n and radial observation points $\rho > 0$, where electrically small lenses continue to behave as causal-perfect for very large regions of space-time. For higher correction terms m>1, the integral in Eq. (60) diverges, however this is the result of the approximations made in equations (20) and (45), which assumed a high momentum regime while keeping the lower bound of integration in Eq. (45). This suggests that these divergences can be regularized by introducing a momentum cutoff in the integral bound. The result however would inevitably depend on $m^{th}$ powers of the electrical size of the lens $\left|\frac{s_{SPP}}{c}\right|^{2m}$, as in Eq. (60), suggesting that these regularized higher contributions can also be neglected for sufficiently thin lenses, essentially equating thin poor-man’s performance with that of the causal-perfect derived in Sections 5.1 and 5.2.

## 6. Conclusions

In this work, we introduced an analytical treatment deriving the space-time point spread functions of superlenses excited by complex frequency waves. The solutions are demonstrated to work particularly well for first and second order excitations owing to the better asymptotic approximation of the series solution obtained for these two modes. While these solutions are derived for *p*-polarized (TM) dipoles, the same methods can be readily extended to include s-polarized (TE) and arbitrarily polarized field excitations in a similar manner. We have shown that the spatial bandwidth and resulting spatial width of the field PSF produce continuously improving resolution as a function of time in logarithmic fashion. This increase is attributed to the exponentially longer time required for the two polariton modes to effectively couple across the surfaces of the lens with increasing momentum, with the coupling decaying exponentially with momentum. This result remains true for both the causal-perfect as well as poor-man’s lenses, with the growth continuing without bound for the former and, for the latter, up to a cutoff wavenumber set by the electrical thickness of the lens, which recedes to infinity for increasingly thin lenses. We further demonstrated that the analytical solutions retain their form for electrically thin lenses as well, even when the lens material lacks magnetic response, which can be intuitively explained by there not being enough distance for the magnetic field components to accumulate unmatched phase. In addition, the analytical model allows combining the Lorentzian material parameters into a single lens quality number $\mathbb{q}$, which determines everything about the performance of the causal-perfect lens, and of electrically thin poor-man’s lenses, with a single figure of merit. Together with the spacetime renormalization to $\mathcal{t}$ and $\mathcal{r}$, rescaled proportionally to the excitation decay rate and lens thickness respectively, and dimensionless wavenumber $\mathcal{k}$, determining the bandwidth and subsequent resolution of the lens, the performance of all lenses can be succinctly standardized. This powerful simplification removes the need for sweeping the numerous parameters that might affect lens performance, recognizing the fundamental physical scaling between the variables. This insight allowed us to explore the resolution gain of superlenses excited by complex frequency waves in the presence of realistic noise in our companion manuscript [23] without the overhead of cumbersome parameters sweeps and reliance on time consuming numerical investigations. Finally, the analytical methods established here can be extended beyond the immediate scope of sub-diffraction imaging and can be used as a mathematical foundation for analyzing related phenomena driven by complex-frequency excitations, e.g., in the field of sensing and field localization [28–34].